\documentclass[10pt,conference,letterpaper]{IEEEtran}
\usepackage{times}
\usepackage[T1]{fontenc}
\usepackage{cmap}
\usepackage[utf8]{inputenc}
\usepackage{amsmath,amssymb}
\usepackage{graphicx}
\usepackage{booktabs}
\usepackage{array}
\usepackage{pifont}
\usepackage{url}
\graphicspath{{figures/}}
\title{Rechecking Root-Cause Analysis Benchmark Comparisons Without Reruns}
\author{%
\IEEEauthorblockN{Tianqi Zhang\textsuperscript{1,2}, Wei Li\textsuperscript{1,2}, Lijun Cai\textsuperscript{1,*}, Lixin Zhao\textsuperscript{1}, Aimin Yu\textsuperscript{1,*}, Dan Meng\textsuperscript{1,2}}
\IEEEauthorblockA{\textsuperscript{1}Institute of Information Engineering, Chinese Academy of Sciences, Beijing, China\\
\textsuperscript{2}School of Cyber Security, University of Chinese Academy of Sciences, Beijing, China\\
\{zhangtianqi, liwei, cailijun, zhaolixin, yuaimin, mengdan\}@iie.ac.cn\\
\textsuperscript{*}Corresponding authors.\\[3pt]
{\footnotesize\parbox{0.88\textwidth}{\centering This work has been submitted to the IEEE for possible publication. Copyright may be transferred without notice, after which this version may no longer be accessible.}}}}
\begin{document}
\hyphenation{ITBench OpenRCA Greptime RCAEval CloudOpsBench}
\renewcommand{\thesubsection}{\arabic{section}.\arabic{subsection}}
\renewcommand{\thesubsectiondis}{\arabic{section}.\arabic{subsection}.}
\maketitle
\pagestyle{plain}
\thispagestyle{plain}

\begin{abstract}
When root-cause analysis (RCA) benchmarks patch labels, metrics, or logs, reported scores can still be recalculated from saved records, yet teams cannot tell if "B beats A" still holds. We introduce proof-carrying RCA evaluation to verify revised comparisons without rerunning methods. It binds claims to versioned contracts, bounds compatible histories via shared case constraints, and decouples verdicts from exact scores to emit checkable certificates, fail-safe abstentions, or targeted log checks. On 510 repaired RCAEval queries, our verifier lifts decided predicates from 91 to 126 (+38.5\%; 134, +47.3\% with one added contract premise) over independent bounds. It flags 13/220 OpenRCA 2 comparisons as unverifiable from six real label edits (4.5$\times$); under controlled Greptime tag hiding, it isolates and resolves 38/66 pairs via verified reads of the 33\% replaced runs. Our framework also derives a 42-bit Sock Shop retention mask that restores subgroup audits.

\end{abstract}
\section{Introduction}

Root Cause Analysis (RCA) benchmarks guide how teams choose fault-diagnosis methods for cloud and microservice systems. Deploying a weaker method based on outdated results directly slows down incident resolution. Yet benchmarks evolve after release: maintainers fix ground-truth labels, swap scoring metrics, patch or rerun execution logs, and update reference files. After a revision, scores saved in old archives can often still be recomputed, but they may no longer support the original claim \textit{"Method B outperforms Method A."} Recomputing a number from saved records is not the same as proving a comparison still holds. When an archive lacks the evidence needed to link old scores to revised rules, the comparison becomes unverifiable---and reusing it unchecked risks acting on silently expired conclusions.

Real RCA benchmark revisions show how fragile comparisons are, even under tiny edits. In OpenRCA 2 [1], just 6 role-label edits across 455 shared cases (1.32\%) put 13 of 220 published leaderboard comparisons (5.9\%) within the shift bound of a role-aware scoring rule, leaving their post-revision directions uncertified from public aggregates---a 4.48$\times$ amplification. In Greptime [2], rerunning only one input variant (\texttt{Split}) flips DeepSeek's median token difference (\texttt{Raw $-$ Split}) from $+18,043$ to $-188,749.5$ while leaving all Holm-adjusted significance verdicts unchanged. In a public ITBench study [3], [4], keeping agent traces untouched while applying a stricter judge and 6 updated targets shrinks \texttt{iter3}'s lead over \texttt{iter7} from $+7$ to $+3$, and finally to $0$.

Once a revision changes evaluation rules, rerunning every historical method is often too expensive or impossible due to environment drift, closed-model updates, or compute limits. Teams must instead rely on existing archives that were never built for the new rules. Reasoning from incomplete archives carries two opposite risks. Bounding each method separately is too loose: it ignores that both methods ran on the same cases with the same ground truth, turning decidable comparisons into false uncertainty. Conversely, judging from total hit counts or applying naive statistical tests to incomplete records hides critical blind spots---such as single-service reliance, paired-significance ambiguity, or silent regressions on cases the baseline solved.

We propose \textbf{Proof-Carrying RCA Evaluation} to verify whether prior comparisons survive benchmark revisions without rerunning diagnosis methods. The framework binds each claim to a versioned evaluation contract, uses shared case constraints to bound score gaps over all valid execution histories, and separates \textit{whether a verdict holds} from \textit{what the exact score is}. When static reasoning cannot decide, it safely abstains---or reads only the key affected logs when available---and emits a compact proof certificate for lightweight independent checking. Running the same checker \textit{before} release also helps maintainers design compact, audit-ready archives.

Our main contributions are:

- \textbf{Versioned verification model and independent checking.} We formalize post-revision verification as compatible-history checking under a versioned contract $C_v$, separating semantic revisions, execution revisions, and archive incompleteness while blocking cross-version claim reuse. By decoupling verdicts from exact values, we define sound five-state semantics and compact certificates checked by standalone scripts with clear trust boundaries.

- \textbf{Rerun-free shared-constraint solving and targeted recovery.} Without rerunning any method, our verifier enforces shared case identities, targets, and candidate structures to compute joint bounds and materializes opposite valid histories to prove archive insufficiency. When static checks stay inconclusive and logs exist, it performs hash-verified targeted reads of affected records. This raises decided RCAEval queries from 91 to 126 (+38.5\%; 134 / +47.3\% with target-in-list) with zero errors, and recovers all 38 affected Greptime pairs by reading only the 112 replaced Split runs (33\%).

- \textbf{Audit-oriented retention design and empirical study.} We characterize the paired and subgroup blind spots of summary tables and move our verifier pre-release to surface missing-field clues and derive compact sufficient retention schemas. A 31--42 bit hit mask captures per-case metric hits across three RCAEval systems (416 B total for Sock Shop vs. 489 B for histograms), and an audit of 129 published comparisons across 10 strata exposes widespread significance and regression blind spots.

\section{Problem Definition: Benchmark Revisions and Comparison Verifiability}

\subsection{Benchmark Revisions, Archive Incompleteness, and Versioned Contracts}

Historical RCA comparisons lose logical support through two kinds of benchmark revisions combined with one practical constraint:

- \textbf{Semantic Revision:} Changes to ground-truth labels, judges, scoring metrics, or reference structures (such as candidate sets or dependency graphs). These change \textit{how correctness is defined}, so prior claims must be re-checked under the new rules.

- \textbf{Execution Revision:} Partial reruns, log patches, or updated eligibility rules that change \textit{which runs count} or which version produced them, while keeping the benchmark questions fixed.

- \textbf{Archive Incompleteness:} When full traces are unavailable and reruns are infeasible, teams must audit an existing archive $R$ that often omits case pairings, row-level version tags, or rank-to-candidate mappings needed by the revised rules.

Because evaluation rules drift across versions, bare scores are never enough. Every version $v$ must pin its rules in a \textbf{versioned evaluation contract $C_v$} specifying five elements:

1. \textbf{Case set and identity:} Case IDs, cross-method pairings, and microservice or fault-type groupings.

2. \textbf{Ground truth and judge rules:} Per-case root-cause labels and matching semantics (e.g., typed judges and aliases).

3. \textbf{Scoring metrics and thresholds:} Per-case scoring, cross-case aggregation formulas (e.g., mean hit rate, median token difference, confidence intervals), and frozen decision thresholds.

4. \textbf{Eligible-run rules:} Valid-run filters, denominator conventions (e.g., early failures), and revision provenance.

5. \textbf{Structural assumptions:} Reference data and declared premises (e.g., closed candidate universe, target-in-list, service dependency graphs).

Let $H$ be a complete underlying execution history recording all compared methods' full outputs, logs, and version provenance across all cases. If $H$ obeys all five clauses of $C_v$ and uniquely determines each method's score, we write $H \models C_v$. Each comparison claim binds to $C_v$ by naming methods $A$ and $B$, the qualitative question (e.g., strict superiority, subgroup robustness, or statistical significance), and the numeric metric. Under a pinned $C_v$, verification asks a single per-query question: \textit{does archive $R$ contain enough evidence to decide this claim?}

\subsection{Compatible History Set and Verdict Semantics}

When archive $R$ omits fields required by $C_v$, multiple complete histories may fit $R$---for instance, identical hit totals can arise from different per-case outcomes, and untagged log rows may come from before or after a revision. We collect all valid histories consistent with $R$ into the \textbf{compatible history set}:

\begin{equation*}
\Omega_v(R) = \{ H \mid H \models C_v \land H \text{ matches } R \text{ on retained fields} \}.
\end{equation*}

Our framework evaluates \textbf{claim verdicts} and \textbf{value determinacy} independently so that uncertain numbers never block a certain decision, and vice versa.

\textbf{Claim Verdict.} For each comparison claim, the framework returns one of five states:

- \textbf{Invalid:} Proves $\Omega_v(R) = \emptyset$. The archive conflicts with $C_v$ (this is a data/contract conflict, not a refutation).

- \textbf{Certified:} Proves $\Omega_v(R) \neq \emptyset$ and the claim holds for every $H \in \Omega_v(R)$.

- \textbf{Refuted:} Proves $\Omega_v(R) \neq \emptyset$ and the claim fails for every $H \in \Omega_v(R)$ (e.g., a tie refutes strict superiority $\Delta > 0$ without proving inferiority).

- \textbf{Ambiguous:} Constructs and verifies two valid histories $H_1, H_2 \in \Omega_v(R)$ with opposite truth values, proving $R$ lacks sufficient evidence.

- \textbf{Unresolved:} None of the above is established; the framework safely abstains.

\textbf{Value Determinacy.} Whenever $\Omega_v(R) \neq \emptyset$, the framework separately reports \textbf{Determined} (the metric takes one exact value across all $H \in \Omega_v(R)$), \textbf{Ambiguous$_V$} (two verified valid histories yield distinct values), or \textbf{Unresolved$_V$} (\texttt{Ambiguous\_V}/\texttt{Unresolved\_V} in records) otherwise.

This split captures two practical facts. First, a claim can be \texttt{Certified} while its exact gap is \texttt{Ambiguous\_V}---if every valid score gap is positive, superiority holds without needing reruns to pin the exact magnitude. Second, a \texttt{Determined} overall gap does not make other queries decidable: paired significance or subgroup stability on the same archive may still be \texttt{Ambiguous} and must be checked separately.

\section{Proof-Carrying Re-Verification Framework}

\subsection{Workflow Overview}

Our framework uses one static verification engine for two tasks: auditing revised benchmarks without rerunning diagnosis methods, and checking candidate archives \textit{before} release to design compact sufficient retention schemas. As shown in \textbf{Figure 1}, each post-revision claim moves through four stages:

1. \textbf{Freeze and bind:} Lock the prior claim and raw archive hashes, and register all revised rules in contract $C_v$ so stale verdicts cannot carry over.

2. \textbf{Static shared-constraint solving:} With zero log reads, bound the score gap over $\Omega_v(R)$ (or a conservative superset) using shared case constraints. If already decided (\texttt{Certified}, \texttt{Refuted}, or \texttt{Invalid}) or if raw logs are unavailable, jump straight to Stage 4.

3. \textbf{On-demand targeted reads:} Only when Stage 2 stays \texttt{Ambiguous} or \texttt{Unresolved} and raw logs exist, hash-verify and read key affected records, then re-run Stage 2.

4. \textbf{Certificate issuance and checking:} Emit a compact proof certificate (verdict, bounds or counterexamples, read receipts, and hash lineage) for standalone verification.

For pre-release checks, candidate archive fields and target audit queries enter Stage 2 directly so counterexamples surface clues about missing fields. The pipeline escalates cost only when needed and never guesses---abstaining safely whenever evidence is incomplete. Its four stages, soundness guarantees, and certificate format are benchmark-agnostic; only the solver and log-reader adapters are tailored to each benchmark's data layout.

\begin{figure*}[t]
\centering
\includegraphics[width=0.95\textwidth,trim=0bp 5bp 0bp 7bp,clip]{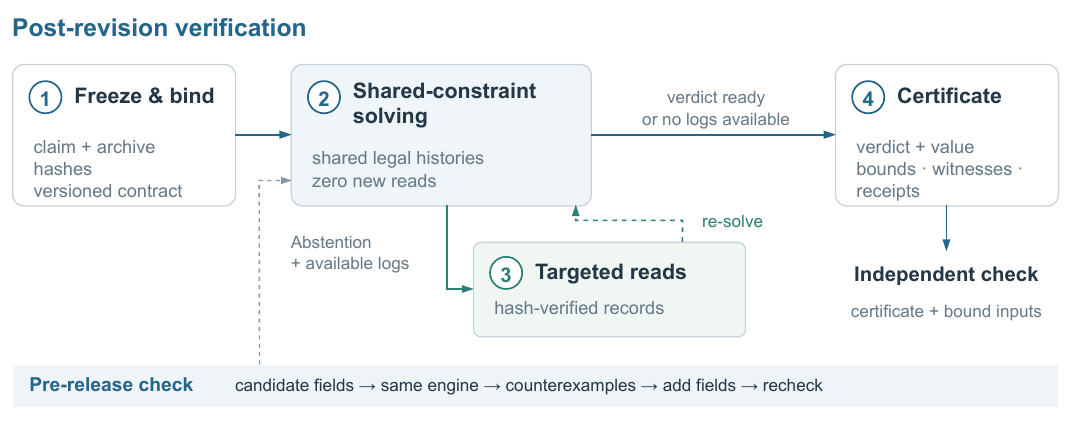}
\caption{Four-stage re-verification with a shared pre-release loop. Targeted reads run only for Ambiguous/Unresolved queries with available logs and return to static solving under the fixed contract. Candidate release fields enter the same engine; counterexamples guide augmentation and rechecking.}
\end{figure*}

\subsection{Contract Binding and Monotonicity}

After a revision, we never overwrite historical scores in place. Instead, we freeze the old claim, archive digests, and old contract, then explicitly register every semantic or execution change under the matching clauses of $C_v$.

Binding must come first because \textit{adding verified historical logs} and \textit{changing evaluation rules} behave differently in logic. Under a fixed contract $C_v$, adding verified records ($R \to R'$) only eliminates histories contradicted by fact, so the compatible set shrinks monotonically and cannot overturn an established verdict:

\textbf{Invariant 1 (Monotonicity under a Fixed Contract).} \textit{For a fixed comparison claim and fixed contract $C_v$, if verified historical records expand $R$ to $R'$ with $\emptyset \neq \Omega_v(R') \subseteq \Omega_v(R)$, then any \texttt{Certified} or \texttt{Refuted} verdict on $R$ remains valid on $R'$.}

Once a revision changes $C_v$, monotonicity breaks. The framework therefore blocks cross-version reuse unless contract equivalence is explicitly proven, encouraging maintainers to record rule changes in structured contracts rather than informal release notes.

\subsection{Shared-Constraint Solving and Targeted Log Recovery}

\textbf{Static joint bounding via shared constraints.} Independent bounds estimate $\min s_B - \max s_A$ separately, implicitly letting methods $A$ and $B$ assume contradictory ground truths or candidate mappings on the same case. Shared-constraint solving enforces one common-sense rule: on every case, $A$ and $B$ share the same case identity, target label, candidate mapping, and eligibility status. Whenever the resulting joint score-gap interval lies entirely on one side of the decision threshold, the claim is safely decided with zero new reads.

A Train Ticket comparison in RCAEval (25 cases, top-5 ranks) illustrates this gain: the archive keeps candidate lists and both methods' rank orders, but hides which rank maps to which candidate name. Independent bounds yield $[-11/125, 14/125]$ (crossing zero). Under the archive contract, both methods share the same mapping, which assigns selected candidates to slots in canonical order. This tightens the interval to $[1/125, 2/125]$ (true value: $+1/125$), certifying strict superiority with no extra reads and no statistical assumptions. \textbf{Figure 2(a)} shows the two bounds on the same scale.

The solver matches its method to metric structure. When the score gap is additive across cases and per-case completions combine independently, let $h_i$ be a shared valid completion for case $i$. The solver computes $\min_{h_i}[s_B(h_i) - s_A(h_i)]$ and $\max_{h_i}[s_B(h_i) - s_A(h_i)]$ per case and sums across cases. Because

\begin{equation*}
\min_{h_i}\bigl[s_B(h_i) - s_A(h_i)\bigr] \ge \min_{h_i} s_B(h_i) - \max_{h_i} s_A(h_i)
\end{equation*}

(and symmetrically for the upper bound), joint bounds are never looser than independent bounds and can be strictly tighter. For non-additive statistics such as cohort medians, the solver explicitly enumerates all valid version and eligibility combinations when tractable. When missing graphs or large candidate sets prevent cheap enumeration, it uses a conservative superset $\overline{\Omega}_v(R) \supseteq \Omega_v(R)$ protected by our second soundness guarantee:

\textbf{Invariant 2 (Soundness under Conservative Supersets).} \textit{For a fixed claim and contract $C_v$, if $\Omega_v(R) \neq \emptyset$ is verified by at least one valid history and $\Omega_v(R) \subseteq \overline{\Omega}_v(R)$, then unanimity on $\overline{\Omega}_v(R)$ implies \texttt{Certified} (if always true) or \texttt{Refuted} (if always false).}

If a relaxed superset crosses the threshold, it may include invalid combinations outside $\Omega_v(R)$. The solver therefore declares \texttt{Ambiguous} only after constructing and independently verifying two valid histories in $\Omega_v(R)$ with opposite verdicts; otherwise it safely abstains as \texttt{Unresolved}.

\textbf{On-demand targeted log reads.} When static solving stays \texttt{Ambiguous} or \texttt{Unresolved} and raw logs exist, Stage 3 reads only the key affected records needed to break the tie---as few as two archived log records for a directional query, or all runs of a replaced strategy while skipping untouched strategies. After verifying provenance and content hashes, it expands $R$ to $R'$ and re-runs Stage 2 (safe by Invariant 1). To avoid silently scoring missing or corrupted logs as zero, receipts distinguish four explicit states: \textit{explicit empty result}, \textit{source unavailable}, \textit{version mismatch}, and \textit{fresh execution}.

\begin{figure*}[t]
\centering
\includegraphics[width=0.95\textwidth,trim=0bp 7bp 0bp 7bp,clip]{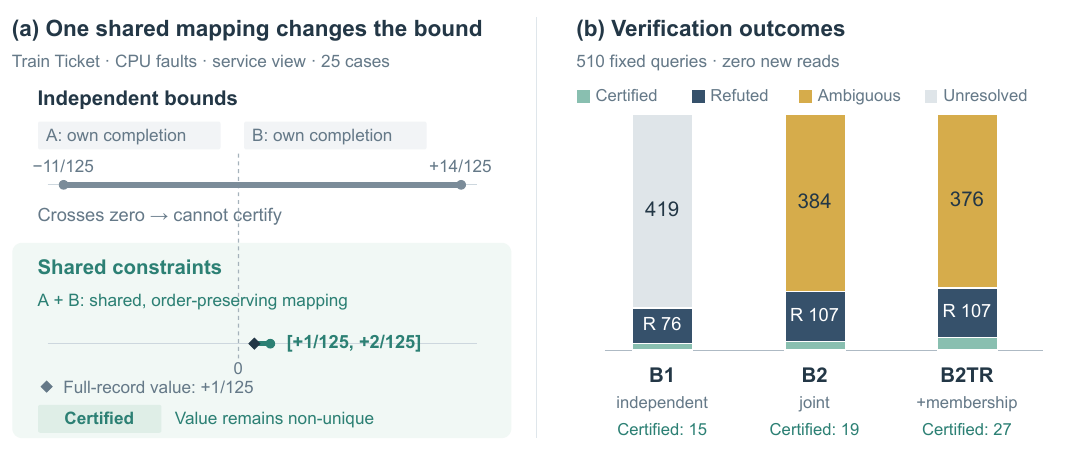}
\caption{Shared constraints: mechanism and verification outcomes. (a) In a 25-case Train Ticket comparison, independent completions allow a gap of [-11/125, 14/125]; a shared, order-preserving mapping narrows it to [1/125, 2/125]. Strict superiority is Certified although the exact value remains non-unique (Ambiguous\_V); the full-record value is 1/125. (b) All three modes use the same 510 queries and zero new reads. Independent bounds (B1) leave 419 Unresolved; opposing valid histories establish 384 Ambiguous under shared constraints (B2) and 376 under the additional target-in-list premise (B2TR).}
\end{figure*}

\subsection{Proof Certificates and Independent Verification}

Stage 4 emits a compact, machine-checkable certificate for every query, recording: (1) the claim and $C_v$ version/hash; (2) separate claim-verdict and value-determinacy states; (3) the rationale (sound bounds for \texttt{Certified}/\texttt{Refuted}, or two opposite valid histories for \texttt{Ambiguous}); (4) per-record read receipts (status, bytes read, hash check); and (5) a hash lineage chain linking stage digests to detect tampering.

Following Proof-Carrying Code [5], complex solving stays outside the Trusted Computing Base (TCB). Standalone scripts verify certificates directly:

- \textbf{Ambiguous verdicts} are checked by re-scoring the two attached histories $H_1, H_2$ under $C_v$ and confirming they match $R$ with opposite verdicts.

- \textbf{Certified / Refuted verdicts} are checked by independently enumerating valid completions (for single queries) or independently recomputing per-case bounds and base score units from public records and binding tables (for large additive grids).

Checkers degrade safely: timeouts, malformed inputs, or runtime errors return \texttt{Unresolved}---never a false \texttt{Certified} or \texttt{Refuted}---and any hash mismatch rejects verification.

\subsection{Query-Driven Pre-Release Retention Design and Summary Auditing}

To avoid choosing between bulky raw logs and unauditable totals-only tables, we run Stage 2 \textit{before} release in two steps: test whether a candidate summary decides planned queries, then use counterexample clues and RCA's hierarchy to design a compact sufficient retention schema. Step 1 also audits already published tables.

\textbf{Step 1: Enumerate all pairings matching summary counts.} Suppose methods $A$ and $B$ solve $a$ and $b$ of the same $N$ cases (for published tables, we recover unique integer counts from printed scores). Given only $R = (a, b, N)$, their shared-hit count $x$ ranges over $[\max(0, a+b-N), \min(a, b)]$, yielding

\begin{equation*}
F = \min(a, b) - \max(0, a+b-N) + 1
\end{equation*}

valid $2 \times 2$ tables, with $B$-only wins $b - x$ and $A$-only wins (regressions of $B$) $a - x$. If per-service hit totals exist, they further constrain per-service allocations. The verifier checks the target query across all valid allocations, returning \texttt{Certified}, \texttt{Refuted}, or verified counterexamples $(H_1, H_2)$ (\texttt{Ambiguous}).

Across all $F$ tables, the net gain $b - a$ is fixed, so overall superiority is always decided. However, totals lock the $2 \times 2$ table only when $F = 1$ (at least one method gets all cases right or all wrong). When $F > 1$, regressions $a - x$ vary and significance can flip---depending on whether the predicate actually changes truth value (e.g., $N = 4, a = b = 2$ has $F = 3$, yet every table gives exact two-sided McNemar $p = 1$). Even if the overall $2 \times 2$ table is unique, omitting case-to-service groupings can still leave leave-one-service-out robustness undecidable (outside trivial all-hit or all-miss cases) [6].

\textbf{Step 2: Four compact retention tiers guided by counterexample clues.} Where two opposite histories diverge provides clues on which fields to add. Exploiting RCA's hierarchy, we organize four progressive retention tiers:

1. \textbf{Overall adoption only.} With base case metadata recording service localization outcomes, totals or top-1 histograms support overall comparisons; adding two counts (\textit{A-only wins}, \textit{B-only wins}) locks the overall $2 \times 2$ table and exact regression count.

2. \textbf{Per-service robustness and case-level paired statistics.} Because a method can hit the root-cause metric only if it first hits the faulty service, any service miss is automatically a metric miss. On top of base metadata recording each case's service and service-level hit/miss, storing \textbf{1 bit per service-hit case} ($s_A + s_B$ bits total) reconstructs per-case outcomes directly---without needing total hit counts or combinatorial decoding.

3. \textbf{Rerun-free re-scoring after metric swaps.} Binary masks do not record \textit{which} candidate was predicted; supporting metric swaps requires storing each case's top-1 predicted candidate name.

4. \textbf{Deep top-$k$ re-scoring.} Changing top-$k$ ranking rules requires retaining full candidate rankings.

Maintainers re-check the augmented archive with the verifier until all planned audit queries are decided.

\section{Experimental Evaluation}

We evaluate our framework across four research questions: how severely revisions break comparisons (RQ1), how much static shared-constraint checking decides with zero reads (RQ2), whether targeted log reads recover verdicts without reruns (RQ3), and whether pre-release checks preserve auditability at low cost while auditing published tables (RQ4). We close with verifier implementation details, trust boundaries, and runtime overhead.

\subsection{Experimental Setup and Data Sources}

We evaluate seven traceable benchmark artifacts across three categories (\textbf{Table I}): real and frozen revisions to measure post-revision damage; controlled incomplete archives (with known full ground truth) to measure static gains, targeted-read cost, and zero-error soundness; and published paper tables to gauge totals-only blind spots in the audited sample.

\begin{table*}[t]
\centering\scriptsize
\setlength{\tabcolsep}{3pt}
\renewcommand{\arraystretch}{1.0}
\caption{\footnotesize Experimental benchmarks, scale, revision or controlled conditions, and section mapping. CA, FA, and JRA denote component localization, fault-type classification, and joint root-cause analysis in CloudOpsBench.}
\begin{tabular}{p{0.13\textwidth}p{0.23\textwidth}p{0.26\textwidth}p{0.07\textwidth}p{0.13\textwidth}}
\toprule
Group \& Benchmark & Scale \& Comparison Setup & Revision Type or Controlled Condition & Section & Source \\
\midrule
Benchmark Revision Scenarios &  &  &  &  \\
OpenRCA 2 & 455 shared cases (500 leaderboard); 220 pairwise metric comparisons & 6 real role-label edits (semantic) & 4.2, 4.4 & Public release \\
Greptime 4-Model Cohort & 14 incidents $\times$ 2 repeats $\times$ 3 strategies $\times$ 4 models = 336 runs & 112 Split runs replaced; hidden version tags (tokens) / old counts + replacement list (accuracy) & 4.2, 4.4 & Public Git commits \\
ITBench Graph-Guided Study & 23 frozen cases (\texttt{iter7} vs. \texttt{iter3}) & Typed judge + 6 author-updated targets (semantic) & 4.2, 4.4 & Author revision \\
RCAEval 3 Systems (Sock Shop primary) & 25 cases each (Sock Shop, Online Boutique, Train Ticket); BARO vs. NSigma & Target metric swapped \texttt{diskio} $\to$ \texttt{latency} on frozen outputs (controlled semantic) & 4.2, 4.5 & Frozen archive \\
Shared-Constraint \& Transfer Scenarios &  &  &  &  \\
RCAEval 510-Query Grid & 150 cases (146 normal + 4 early fail); 15 groups $\times$ 17 configs $\times$ 2 views = 510 queries & Hidden rank-to-name mapping + shared-constraint ablation + top-$k$ masking & 4.3, 4.4, 4.6 & Execution archive \\
CloudOpsBench [7] & Two 96-case frozen archives (Mimo \& DeepSeek) & Missing case-level reference details (24 decision queries \& 8 CA/FA/JRA tasks) & 4.3, 4.4 & CloudOpsBench \\
Community Published-Table Audit &  &  &  &  \\
Published RCA Comparison Tables & 129 undirected 0/1 pairs over 10 strata (2,688 candidate comparisons, 258 directed, multi-run averages excluded) & Total hit counts only & 4.5 & Paper archives \\
\bottomrule
\end{tabular}
\end{table*}

\textbf{Protocol and checking modes.} All runs are deterministic over frozen archives; we report exact logical verdicts and never pool across datasets or break ties silently. On incomplete archives, we compare four progressive modes aligned with Section III: (1) \textbf{Independent bounds} (baseline bounding each method separately); (2) \textbf{Shared-constraint bounds} (Section 3.3 static solving under the default \textit{closed candidate universe} assumption, where the true root cause lies in the case's candidate set but not necessarily in the truncated ranking); (3) \textbf{Shared constraints + target-in-list} (adding membership of the true root cause in the retained ranking without revealing its rank); and (4) \textbf{Targeted historical recovery} (hash-verified reads of affected logs when static checks remain undecided). An independent \textbf{Oracle} on the full repaired archive verifies zero false verdicts across all four modes.

\subsection{RQ1: How Severely Do Benchmark Revisions Break Existing Comparisons?}

We examine three real benchmark revisions and one controlled metric swap to see what kinds of conclusions break when benchmarks change.

\textbf{1. Tiny label edits amplify at the comparison level (OpenRCA 2, semantic revision).} Across the 455 cases shared by OpenRCA 2 v2.0.0 and v2.1.0---beyond 152 pre-existing discrepancies between the public SDK scorer and authoritative labels---only 6 role-label edits came from the version update (1.32\% of shared cases). Because the public archive stores only 500-case leaderboard aggregates without per-case outputs, we conservatively assume the 45 non-shared cases stayed fixed and bound each edit under our role-aware scoring rule across precision, recall, F1, and EM: each edit shifts a paired score gap by at most 1.0 case-point (0.2 percentage points on 500 cases), so 6 edits shift any gap by at most 1.2 percentage points.

Under this bound, \textbf{13 of 220 method-pair and metric comparisons (5.9\%)} have printed gaps of at most 1.2 percentage points and remain uncertified (\texttt{Unresolved}---termed \textit{unverifiable} in brief) from the public aggregates alone, identifying which comparisons require case-level predictions before their post-revision directions can be certified. This \textbf{4.48$\times$} ($\approx$4.5$\times$) amplification over the 1.32\% edited-case rate (6/455) shows that even when nearly 99\% of labels remain untouched, close leaderboard margins widely lose certification guarantees.

\textbf{2. Judge and target revisions erase an entire lead with frozen traces (ITBench, semantic revision).} On 23 frozen ITBench cases with untouched agent traces, native scoring gives \texttt{iter3} (21/23) a $+7$ lead over \texttt{iter7} (14/23). Switching to the authors' stricter typed judge (checking namespace, entity kind, name, and aliases) drops hits to 15 vs. 12 ($+3$ lead). Adopting the authors' 6 revised targets brings both to 12 vs. 12, erasing the lead to $0$. Under Section 2.2's semantics, the revised contract proves a net-zero tie (refuting strict superiority without proving equivalence), making the old $+7$ claim severely misleading.

\textbf{3. Partial log reruns flip winners via eligibility drift, with diverging query impacts (Greptime, execution revision).} Greptime compares three input formats---Raw logs, Semantic Graph, and Split logs---across 14 cloud incidents using median input-token difference (\texttt{Raw $-$ Split}) over \textit{eligible} incidents (negative means Raw saves tokens). Between commits \texttt{746e3f7} and \texttt{9672f3}, maintainers reran only Split's 112 runs while keeping Raw and Semantic Graph untouched.

- \textit{Eligibility drift flips the median.} Because Greptime aggregates only over eligible incidents, rerunning Split changed DeepSeek's eligible set from 5 incidents (\texttt{001--004, 010}) to 6 (\texttt{001--004, 006, 014})---only 4 in common (\texttt{001--004}). DeepSeek's median token gap flipped from $+18,043$ (Split cheaper) to $-188,749.5$ (Raw cheaper). Yet on the four incidents eligible in both releases (\texttt{001--004}), the median favored Raw in both versions---moving from $-232,284$ to $-752,586.25$ tokens---confirming that the headline flip came from eligibility drift rather than an efficiency reversal.

- \textit{Different queries react in opposite ways.} Across the 8 Raw-vs-Split comparisons (out of 16 total tests across 4 models $\times$ 2 metrics $\times$ 2 strategy pairs; paired sign tests with Holm correction, $\alpha = 0.05$), all 8 medians changed, 5 raw $p$-values changed, and 6 Holm-adjusted $p$-values changed, yet \textbf{0/8} significance verdicts flipped. Under a practical adoption rule requiring Raw to both save tokens on eligible incidents and match or beat Split's accuracy across all 28 runs, however, \textbf{3/4} models flipped their adoption verdict (\textbf{0/4} when restricted to common eligible incidents).

\textbf{4. Metric swaps let summaries certify overall adoption while hiding subgroup risk and exact CIs (RCAEval Sock Shop, controlled semantic revision).} On Sock Shop's 25 cases (5 services $\times$ 5 cases), BARO and NSigma localize faulty services and specific metrics. Keeping frozen rankings fixed while swapping the target metric from \texttt{diskio} (absent from frozen rankings---unscorable, not zero) to \texttt{latency} gives a tie on top-1 service localization (21/25 each) and a $+3$ net lead for NSigma on \texttt{latency} (9 vs. 6, or $+12$ pp; Online Boutique and Train Ticket give $-5$ and $0$).

A 489 B archive (410 B base metadata + 79 B new-metric histogram) safely \texttt{Certifies} overall adoption (\textit{metric lead with non-worse service accuracy}), yet drops per-case ownership for \texttt{latency}, breaking two deeper audits (\textbf{Figure 3}):

- \textit{Single-service reliance (\texttt{Ambiguous}).} On real data, leave-one-service-out (LOCO) still leaves NSigma ahead by $+1$ after removing the top service (\texttt{user}). Without case ownership, however, the verifier constructs a summary-consistent completion placing all $+3$ net wins inside \texttt{user}, dropping the lead to $0$ when \texttt{user} is removed.

- \textit{Exact CI endpoints vs. qualitative significance.} For the 95\% paired Wald CI of the $+12$ pp lead, real data gives $[-4.9, +28.9]$ pp (exact McNemar $p = 0.375$), while another valid pairing widens it to $[-8.2, +32.2]$ pp. Exact endpoints are \texttt{Ambiguous\_V}, yet because every valid 95\% CI crosses zero, \textit{"not statistically significant"} is still safely \texttt{Certified}.

In short, small semantic or execution revisions routinely break prior comparisons, and a single revision affects overall adoption, subgroup stability, and significance differently---requiring query-specific contracts under $C_v$.

\begin{figure*}[t]
\centering
\includegraphics[width=0.95\textwidth,trim=0bp 11bp 0bp 2bp,clip]{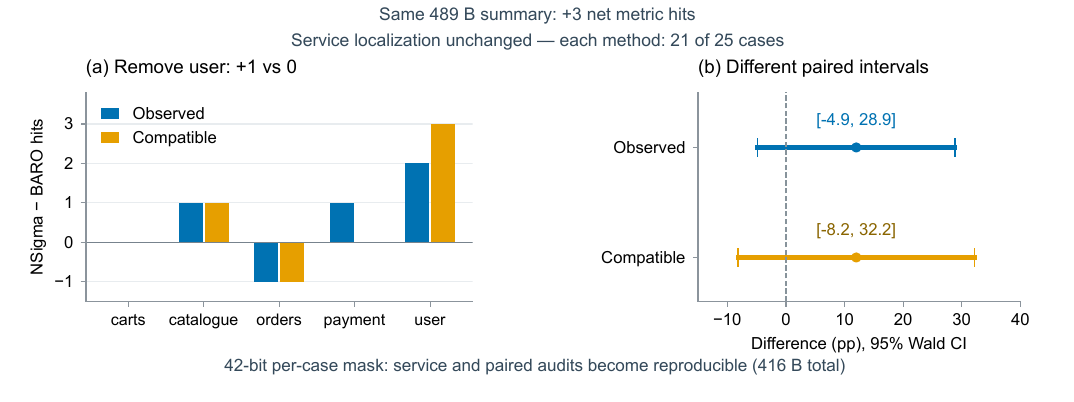}
\caption{The same 489 B Sock Shop summary (79 B gzipped histogram + 410 B metadata) certifies overall adoption but admits opposite remove-user verdicts and distinct paired Wald intervals. A 42-bit mask (6 B packed, 416 B total) restores LOCO and named paired audits.}
\end{figure*}

\subsection{RQ2: How Much Can Static Shared-Constraint Verification Decide With Zero New Reads?}

To measure pure static logical gains without cross-algorithm noise, our RCAEval 510-query grid fixes PageRank and compares its default setting against 17 hyperparameter variants (damping, iterations, graph direction) across both service and metric views for strict superiority ($\Delta > 0$). The incomplete archive keeps candidate lists and both rank orders but hides rank-to-name mappings. Before evaluation, we fixed 70/150 cases with node-ID/name mismatches in the public archive without changing any raw ranking; 4 early failures stay in group denominators as misses for both methods, and the 146 normal cases form 4,964 case-view pairs.

\begin{table*}[t]
\centering\scriptsize
\setlength{\tabcolsep}{3pt}
\renewcommand{\arraystretch}{1.0}
\caption{\footnotesize Static verification on the 510 repaired RCAEval queries. Independent bounds omit shared constraints (\texttt{Unresolved}); both shared-constraint bounds (384) and shared constraints + target-in-list (376) materialize verified opposite valid histories within their respective domains (\texttt{Ambiguous}). Contradictions are checked against the full repaired archive (Oracle).}
\begin{tabular}{p{0.22\textwidth}p{0.20\textwidth}p{0.10\textwidth}p{0.12\textwidth}p{0.08\textwidth}}
\toprule
Checking Mode & Decided (\texttt{Certified} / \texttt{Refuted}) & \texttt{Ambiguous} & \texttt{Unresolved} & Contradictions \\
\midrule
Independent Bounds & 91 (15 / 76) & --- & 419 & 0 \\
Shared-Constraint Bounds & 126 (19 / 107) & 384 & 0 & 0 \\
Shared Constraints + Target-in-List & 134 (27 / 107) & 376 & 0 & 0 \\
Full Repaired Archive (Oracle) & 510 (---) & 0 & 0 & 0 \\
\bottomrule
\end{tabular}
\end{table*}

\textbf{1. Why shared constraints boost decidability and map information limits.} As shown in \textbf{Table II} and \textbf{Figure 2(b)}, coupling both configurations on shared cases lifts safe decisions by \textbf{+38.5\%} (doubling service-level decisions from 15 to 30) with zero contradictions; disabling shared binding immediately reverts to 91, confirming the gain comes strictly from joint constraints. Adding \textit{target-in-list} (true on all 146 normal cases without revealing ranks) adds 8 more \texttt{Certified} verdicts---all in Train Ticket's metric view---reaching \textbf{+47.3\%} (metric-view progression: 76 $\to$ 96 $\to$ 104). For all 384 undecided queries under shared constraints---and likewise for all 376 remaining queries after re-constructing and verifying witnesses within the tighter target-in-list domain---the solver materializes opposite valid histories whose recomputed score gaps all match, proving exact archive limits rather than solver weakness.

\textbf{2. Different missing fields break different verdicts.} Almost all shared-constraint gains in Table II are \texttt{Refuted} (31/35), whereas all target-in-list gains are \texttt{Certified} (8/8). Two controlled ablations explain why:

- \textit{Masking top ranks} (hiding top-2 to top-5 while keeping candidate lists intact): total decisions fall from 126 to 56 (hiding the bottom 4 ranks changes 0/126). Hiding just the top 2 ranks keeps most \texttt{Certified} verdicts (13/19) but cuts new \texttt{Refuted} gains from 31 to 4.

- \textit{Dropping the closed candidate universe:} total decisions fall from 126 to 71---keeping most \texttt{Refuted} gains (23/31) while wiping out all 19 \texttt{Certified} verdicts to \textbf{0}.

In this grid, masking top ranks mainly weakens refutations, while adding the target-in-list premise certifies eight more queries.

\textbf{3. Why naive statistical shortcuts fail on incomplete archives.} When missing ranks block logical decisions, dropping or zero-filling missing cases and running standard paired tests is unsafe. On the top-2 masked archive:

- A one-sided paired $t$-test ($\alpha = 0.05$) on visible cases flags 14 non-degenerate "significant wins" (excluding 1 zero-variance $n=2$ case). For 3 of these, the full-archive score gap is nonpositive; \textbf{10 rely on at most three visible cases}.

- Zero-filling masked cases still flags 10 wins and makes the exact same 3 errors; exact sign tests flag 2 wins, both wrong.

- Bonferroni correction drops paired $t$-test discoveries to \textbf{0}.

Paired tests assess statistical significance on the visible cases rather than deterministic guarantees over missing ranks. Checking instead whether \textit{every} compatible completion yields a positive full-archive score gap requires neither distributional assumptions nor multiplicity penalties: on the same masked archive, our verifier certifies \textbf{13 wins}, all consistent with the complete archive (\textbf{0 errors}).

\begin{table*}[t]
\centering\scriptsize
\setlength{\tabcolsep}{3pt}
\renewcommand{\arraystretch}{1.0}
\caption{\footnotesize Cross-benchmark transfer on CloudOpsBench (exact logical verdicts; 24 decision queries and 8 CA/FA/JRA groups are independent and not summed; CA and FA/JRA totals match across Mimo and DeepSeek).}
\begin{tabular}{p{0.20\textwidth}p{0.10\textwidth}p{0.12\textwidth}p{0.14\textwidth}p{0.08\textwidth}p{0.16\textwidth}}
\toprule
Evaluation Task & Scale & Independent Bounds & Shared-Constraint Bounds & Net Gain & Transfer Behavior \\
\midrule
24 Decision Queries (Mimo) & 96 cases & 2/24 & 8/24 & +6 & Positive transfer \\
24 Decision Queries (DeepSeek) & 96 cases & 2/24 & 12/24 & +10 & Positive transfer \\
Component Localization (CA, both models) & 8 groups & 8/8 & 8/8 & 0 & Already exact independently \\
Fault Type / Joint RCA (FA / JRA, each, both models) & 8 groups & 0/8 & 3/8 & +3 & Effective when gap crosses threshold \\
\bottomrule
\end{tabular}
\end{table*}

\textbf{4. Cross-benchmark transfer (CloudOpsBench).} Running the same verifier on CloudOpsBench's two 96-case archives with missing case-level reference details (\textbf{Table III}) yields clear gains whenever independent bounds straddle the threshold (+6 on Mimo, +10 on DeepSeek, and +3 each on FA and JRA), while leaving already exact tasks (CA, 8/8) untouched. Overall, static shared-constraint verification transfers reliably across benchmarks with zero reads and zero errors.

\subsection{RQ3: Can Targeted Historical Recovery Resolve Unverifiable Comparisons Without Reruns?}

When static checks stop at \texttt{Ambiguous} or \texttt{Unresolved}, we test whether reading only key affected logs recovers verdicts without rerunning methods---contrasting a real revision that lacks case-level outputs (OpenRCA 2) with other revisions and controlled gaps where raw records remain available.

\textbf{1. Recovering missing version provenance via targeted reads (Greptime controlled test).} When run logs are merged into summary tables, row-level commit provenance is often lost. Using the revision in \textbf{Figure 4(a)}, we test two archive views: the token query retains candidate run values with commit tags hidden, whereas the 66-pair accuracy matrix starts from pre-revision aggregate counts and the list of replaced runs:

- \textit{Single directional query.} As shown in \textbf{Figure 4(b)}, under the controlled assumption that at most one Split run record is stale, hiding commit tags leaves DeepSeek with 6 valid median token differences (5 negative, 1 positive), making both verdict and value \texttt{Ambiguous}. Targeted recovery reads and hash-verifies just \textbf{two archived log records} (repeat 1 of incidents \texttt{004} and \texttt{010}; 126,142 B total: 124,457 B raw logs + 1,685 B receipts). Confirming both belong to the post-revision commit eliminates the sole positive median and \texttt{Certifies} \textit{"Raw saves tokens"} while the exact median stays \texttt{Ambiguous\_V}. A contradictory query forcing the old eligible set (\texttt{010} still eligible) onto the new commit has no valid history and is immediately flagged \texttt{Invalid}.

- \textit{Verifiable certificate record.} The resulting record (\texttt{GRE-TOK-CERT} for query \texttt{q\_token\_saving}) binds old/new commits (\texttt{746e3f7} $\to$ \texttt{9672f3}), logs verified read receipts for incidents \texttt{004} and \texttt{010}, separates \texttt{saving: Certified} from \texttt{median: Ambiguous\_V}, and attaches a five-stage hash lineage chain (detailed in the Appendix and the reproduction package).

- \textit{Full 66-pair matrix (112 replaced runs, 38/66 pairs).} With only the pre-revision aggregate counts and the replacement list across all 66 pairwise comparisons (4 models $\times$ 3 strategies), revised accuracy remains open for all 38 Split-involving pairs. Isolating and reading only the \textbf{112} replaced Split runs (33\% of 336 total runs, skipping untouched Raw and Semantic Graph runs) resolves \textbf{38/38} affected pairs (37 directional, 1 tie).

\textbf{2. Targeted reads on other benchmarks.} On \textbf{ITBench}, the old per-case scores bound the lead under the revised targets to $[-5/23, 7/23]$, leaving its direction open; reading 12 alternative-target records (192,277 B) confirms a 12--12 tie under the typed judge, while a separate lead-count query under the original targets reads terminal logs and target records for 2 of 23 cases (38,587 B) to tighten its bounds. On \textbf{RCAEval}, restoring all 70 queries broken by top-5 rank masking takes a median of \textbf{5 reads per query} (55/146 cases total). On \textbf{CloudOpsBench}, all 24 decision queries close to \textbf{24/24} in 14--24 reads (<600 B total).

\textbf{3. Upfront artifact retention governs rerun-free recovery.} Together, these cases draw a clear boundary: when replacement run logs or revised target records are preserved, targeted reads settle post-revision comparisons without rerunning methods---resolving all \textbf{38/38} affected Greptime pairs and confirming a 12--12 tie on ITBench under the typed judge and revised targets. Conversely, when a release retains only leaderboard aggregates as in OpenRCA 2, static bounds isolate the 13 close comparisons at risk, but none can be certified post hoc without case-level predictions.

\begin{figure*}[t]
\centering
\includegraphics[width=0.95\textwidth,trim=0bp 7bp 0bp 4bp,clip]{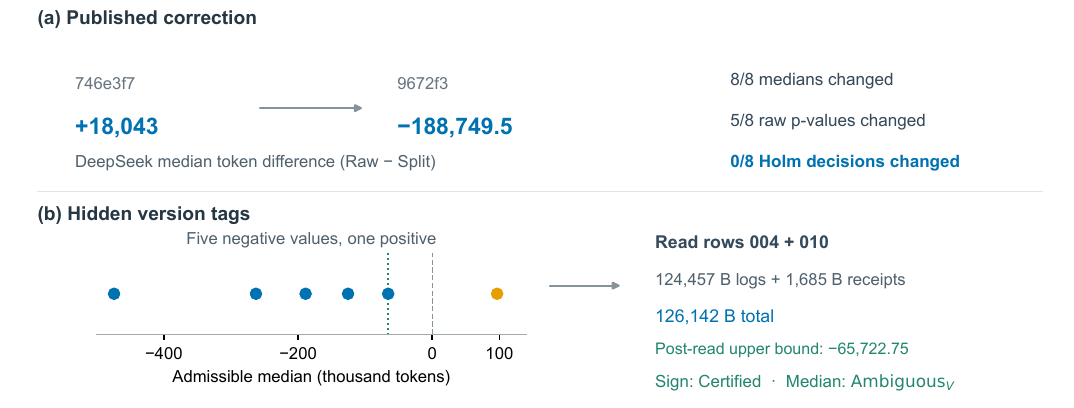}
\caption{Greptime: publisher revision 746e3f7 to 9672f3 changes the Raw-minus-Split median from +18,043 to -188,749.5. Five of eight raw sign-test p-values change, but none of the eight Holm-adjusted decisions changes. Under controlled hidden version tags, two hash-verified row reads and receipts (126,142 B) certify the saving direction while the exact median remains ambiguous. In (b), the six dots show the admissible medians before reading when at most one Split run record is stale; the dotted line marks the post-read upper bound of $-$65,722.75 tokens.}
\end{figure*}

\subsection{RQ4: Can Pre-Release Checks Preserve Future Auditability at Low Cost?}

We test Section 3.5's two-step workflow---check candidate summaries, add compact sufficient fields, and re-check---on three RCAEval systems and 129 published comparisons across 10 strata.

\textbf{1. End-to-end "check--augment--recheck" workflow (Sock Shop).} On Sock Shop's 25 cases (BARO vs. NSigma), we run standalone checker \texttt{rcc\_check.py} against four audit goals: (1) overall adoption; (2) leave-one-service-out robustness (LOCO); (3) case-level paired statistics (exact McNemar test and Wald CI); and (4) rerun-free re-scoring after a future metric swap.

- \textit{Checking the candidate summary.} Tier 1 pairs 410 B of base case metadata (service, service-hit flags, old-metric flags) with a 79 B metric histogram (489 B total). Both methods localize the correct service in 21 of 25 cases and score 6 vs. 9 on \texttt{latency}. Enumerating all summary-consistent allocations certifies overall adoption and \textit{"95\% CI crosses zero,"} but leaves LOCO, exact CI endpoints, and exact $p$-values undetermined because the same 6 vs. 9 totals can distribute differently across services.

- \textit{Replacing histograms with a 42-bit hit mask.} Each method has 21 service-hit cases (the other 4 per method must be metric misses), so $21 + 21 = 42$ bits reconstruct every per-case outcome and service grouping---making LOCO and named paired tests fully recomputable. Bit-packed (6 B $\to$ \textbf{416 B} total) or individually gzipped (26 B $\to$ \textbf{436 B} total), the mask is \textbf{smaller than the 489 B histogram summary}. Restoring auditability comes from preserving case ownership, not adding aggregate statistics.

- \textit{Supporting metric swaps and deep rankings.} Because a \texttt{0} bit does not record which metric was predicted, Tier 3 stores top-1 candidate names (299 B $\to$ \textbf{709 B} total, +220 B over Tier 1) to enable rerun-free top-1 metric swaps, while Tier 4 retains full rankings (14,389 B) for deep top-$k$ changes (\textbf{Table IV}).

\begin{table*}[t]
\centering\scriptsize
\setlength{\tabcolsep}{3pt}
\renewcommand{\arraystretch}{1.0}
\caption{\footnotesize Four retention tiers on Sock Shop by audit requirement. Base metadata, histogram, and top-1 names use canonical \texttt{gzip(JSON)}; the hit mask lists bit-packed (6 B $\to$ 416 B total) and standalone gzipped (26 B $\to$ 436 B total) sizes; full rankings show uncompressed size.}
\begin{tabular}{p{0.14\textwidth}p{0.13\textwidth}p{0.12\textwidth}p{0.09\textwidth}p{0.08\textwidth}p{0.15\textwidth}p{0.12\textwidth}}
\toprule
Retention Tier & Extra Payload & Total Size & Overall Adoption & LOCO (Per-Service) & Paired Statistics & Metric-Swap Re-Scoring \\
\midrule
1. Metric histogram & 79 B & 489 B & Yes & No & Partial (verdict only, value ambiguous) & No \\
2. 42-bit hit mask & 6 B packed; 26 B gzip & 416 B; 436 B gzip & Yes & Yes & Named tests supported & No \\
3. Top-1 candidate names & 299 B & 709 B & Yes & Yes & Yes & Yes \\
4. Full rankings & --- & 14,389 B & Yes & Yes & Yes & Yes \\
\bottomrule
\end{tabular}
\end{table*}

\textbf{2. Three-system comparison: 31--42 bits suffice, and redundant fields are flagged.} Across all three RCAEval systems (\textbf{Table V}), per-case hit masks need only 31--42 bits (4--6 B packed)---far smaller than gzipped histograms (64--79 B). On Sock Shop and Online Boutique, fixed-width masks cost just 8 and 6 bits above the combinatorial lower bound (given totals) while supporting direct per-case lookup without decoding. On Train Ticket, both methods score 0 hits on \texttt{latency} (0-bit combinatorial limit), so totals already pin every case; we therefore do not count Train Ticket as added recovery, showing that pre-release checking also detects when totals already suffice.

\begin{table*}[t]
\centering\scriptsize
\setlength{\tabcolsep}{3pt}
\renewcommand{\arraystretch}{1.0}
\caption{\footnotesize Per-case hit masks vs. histogram summaries across three RCAEval systems. Theoretical bounds condition on service-hit indices and total metric hits; packed sizes round to whole bytes; histograms show actual gzip file sizes.}
\begin{tabular}{p{0.14\textwidth}p{0.20\textwidth}p{0.14\textwidth}p{0.16\textwidth}p{0.16\textwidth}}
\toprule
System & Service-Hit Cases (Both Methods) & Per-Case Hit Mask & Theoretical Bound (Given Totals) & Metric Histogram (gzip) \\
\midrule
Sock Shop & 21 / 21 & 42 bit (6 B) & 34 bit & 79 B \\
Online Boutique & 18 / 14 & 32 bit (4 B) & 26 bit & 75 B \\
Train Ticket & 17 / 14 & 31 bit (4 B) & 0 bit & 64 B \\
\bottomrule
\end{tabular}
\end{table*}

\textbf{3. Auditing 129 published comparisons across 10 strata.} Totals alone admit multiple $2 \times 2$ tables even in our own benchmarks: Sock Shop $(6, 9, 25)$ gives $F = 7$, Online Boutique $(12, 7, 25)$ gives $F = 8$, and ITBench $(14, 21, 23)$ gives $F = 3$. Checking 129 strict 0/1 comparisons filtered from 2,688 published comparisons (\textbf{Figure 5}) exposes two widespread gaps:

- \textit{Undetermined significance (11/129 pairs, 22 directional).} Ten of the 11 pairs are from DecompRCA and lack public case-level data (e.g., DecompRCA Table 6 [8], 17/125 vs. 31/125, admits exact McNemar $p$-values from $1/8192$ to $0.0595$, crossing $\alpha = 0.05$); the remaining pair (Hu et al. Table 4 [9]) has public case-level data and turns out to be non-significant ($p = 0.2007$). Outside this 129-pair pool, OpenRCA's published 38/335 vs. 30/335 [10] similarly admits 31 valid pairings, only 3 of which are significant. Reporting just \textbf{two extra counts} (\textit{A-only wins}, \textit{B-only wins}) next to totals locks the exact $2 \times 2$ table without releasing raw logs.

- \textit{Hidden regressions (70/80 always-significant pairs).} Even among 80 comparisons significant under \textit{all} valid pairings, 70 remain compatible with the new method failing on \textit{every} baseline-solved case. Discordant counts expose total regressions, while locating \textit{which services} regressed requires case-level grouping and hit masks.

\begin{figure*}[t]
\centering
\includegraphics[width=0.92\textwidth,trim=0bp 19bp 0bp 15bp,clip]{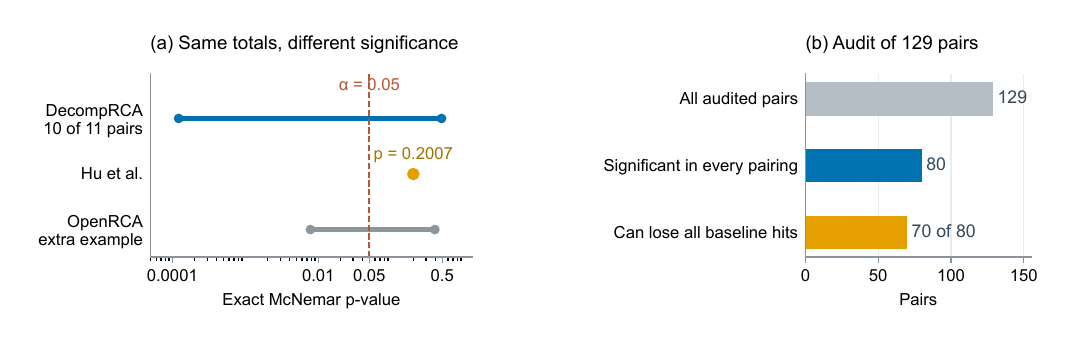}
\caption{Published-table audit. (a) Ten of the 11 significance-ambiguous pair-strata are from DecompRCA and lack public case-level data; the remaining Hu et al. pair has observed p=0.2007. Panel (a) uses a logarithmic p-value axis; the dashed line marks $\alpha = 0.05$. The OpenRCA row is an additional example outside the 129-pair census; the DecompRCA line is the envelope across its ten pairwise ranges. (b) Of 129 pairs, 80 are significant under every valid pairing; 70 of those 80 admit losing every baseline hit.}
\end{figure*}

\subsection{Verifier Implementation, Trust Boundaries, and Checking Overhead}

\textbf{Table VI} summarizes our four standalone verification scripts and their explicit trust boundaries (line counts appear in the table). Complex upstream solvers and search schedulers stay outside the TCB; users trust only these compact checkers, contract encodings, base scoring rules, and hashed inputs.

\begin{table*}[t]
\centering\scriptsize
\setlength{\tabcolsep}{3pt}
\renewcommand{\arraystretch}{1.0}
\caption{\footnotesize Responsibilities, dependencies, and explicit trust assumptions of standalone verification scripts.}
\begin{tabular}{p{0.13\textwidth}p{0.30\textwidth}p{0.10\textwidth}p{0.13\textwidth}p{0.22\textwidth}}
\toprule
Verified Target & Script \& Mechanism & Size (lines/SLOC) & Dependencies & Explicit Trust Assumptions \\
\midrule
Single-query verdicts (Sock Shop, Greptime, ITBench) & \texttt{rcc\_check.py}: core \texttt{check()} enumerates valid completions under 5-state rules; returns \texttt{Unresolved} on timeout/error & 3,091 / 2,730 (core 454) & Stdlib only & Archive \& contract canonicalization, statistical parameters, 410 B skeleton, source versions \& judge rules \\
Counterexample witness examples & \texttt{verify\_witness.py}: checks schema, score parity, and opposite verdicts without importing \texttt{rcc\_check} & 645 / 539 & Stdlib only & Witness construction, contract adapter, base scoring semantics \& record hashes \\
RCAEval 510-query bounds & \texttt{verify\_grid.py}: independently recomputes per-case supports \& bounds from public records & 323 / 292 & Stdlib + numpy & \texttt{avg@5} scoring rule, 70/150 case name-mapping repair, per-case independent support \\
RCAEval 5,256 base score units & \texttt{verify\_scorer\_parity.py}: independently recomputes every base score unit & 100 / 84 & Stdlib only & Raw ranking file integrity \& base scoring rule \\
\bottomrule
\end{tabular}
\end{table*}

\textbf{Consistency, tamper resistance, and latency.} The joint solver matches exhaustive enumeration on all 4,964 RCAEval case-views, with zero deviation across all 5,256 base score units and 510 queries. Standalone checkers rejected \textbf{6/6} forged witnesses, and the artifact manifest check caught \textbf{8/8} single-byte tampering edits. On Windows (Python 3.14.3), Sock Shop's \texttt{wald\_ci} check took a median of \textbf{0.1196 ms} (500 runs), and standalone verification of a Sock Shop LOCO witness pair took \textbf{167.174 ms} (20 runs, including subprocess startup)---fast enough for routine pre-release and post-revision checking.

\section{Related Work and Threats to Validity}

\subsection{Related Work}

\textbf{RCA benchmarks and evaluation auditing.} Reproducible suites such as RCAEval [11] and OpenRCA [10] established microservice RCA evaluation, with recent extensions to multi-dataset suites [12], on-call operations [13], and real-world telemetry [14]. Yet benchmark conclusions are fragile: pooling across subsystems can mask ranking reversals [15]; aggregate scores mask retrieval, call-graph, and causal-evidence blind spots [8], [16], [17]; and minor harness or scoring changes can alter reported results [18], [19], [20]. Hu et al. [15] rerun methods across two RCAEval releases and find that 6 of 18 comparisons change sign, while Post-Audit Mirage [21] studies offline verification and evidence recovery for deployment safety in synthetic settings. In contrast, we verify revised RCA comparisons without reruns directly from frozen archives under versioned contracts, identify which additional records settle an undecided claim, and derive compact sufficient retention schemas.

\textbf{Cross-domain benchmark evolution and retention.} Revision-driven comparison failure spans domains. In defect prediction, Shepperd et al. [22] showed that multiple NASA dataset versions and missing preprocessing records break published comparisons and meta-analyses. In vision, Northcutt et al. [23] found that correcting labels substantially changed model rankings on the originally mislabeled subset of ImageNet. In coding agents, SWE-bench Verified filtered 68.3\% of the 1,699 annotated samples and superseded the old split [24], while the SWE-bench team requires per-instance predictions, logs, and trajectories for Lite, Verified, and Multilingual submissions [25]. Mature systems and IR benchmarks enforce retention by policy---TPC mandates full disclosure and machine-readable files [26], SPEC CPU2017 requires configuration disclosure [27], and NIST's TREC 2021 publishes expanded judgments for re-scoring [28]. We bring this retention discipline to RCA as query-driven, compact sufficient schemas backed by automated checking.

\textbf{Incomplete-information reasoning and proof-carrying verification.} Our compatible-history model adapts certain-answer reasoning from databases [29], [30] and partial-identification bounds from econometrics [31] to couple two compared methods' rankings across versioned contracts $C_v$. Unlike single-scalar partial identification or one-off sensitivity studies [21], [32], [33], we model coupled two-method rankings across revisions and issue query-specific certificates. Following Proof-Carrying Code [5], we separate proof construction from compact standalone checkers to shrink the TCB, embedding classical paired tests and confidence intervals [34], [35], [36] inside contract-bound queries.

\subsection{Limitations and Threats to Validity}

\textbf{Practical limitations.} While the four-stage pipeline and certificate format are general, solver and log-reader adapters must be built per benchmark. Fast per-case decomposition requires additive metrics and tractable candidate sets; non-additive metrics (such as medians) or large candidate spaces require explicit enumeration or conservative supersets (trading extra safe abstentions for zero false positives). In addition, contracts must be structured explicitly; undeclared revisions in free-text release notes are not yet extracted automatically.

\textbf{Internal validity.} Custom solvers and parsers can contain bugs, and on the RCAEval 510-query grid we repaired 70/150 cases with node-ID/name mismatches (without altering raw rankings). Section 4.6 mitigates these risks through full-enumeration parity, independent recomputation of all 5,256 base score units, standalone checks of single-query verdicts and witnesses, and artifact-manifest tamper checks.

\textbf{Construct validity.} We explicitly distinguish three size measurements rather than conflating them: \textbf{logical bit counts} (e.g., 31--42 bits) and \textbf{byte-packed sizes} (4--6 B) reflect retained information granularity, whereas \textbf{canonical \texttt{gzip(JSON)} file sizes} (e.g., 436 B for gzipped mask + metadata vs. 79/75/64 B for gzipped histograms) measure actual serialized storage footprints. On Sock Shop, paired confidence intervals and leave-one-service-out (LOCO) checks measure distinct properties---statistical uncertainty versus subgroup stability---and do not substitute for one another.

\textbf{External validity.} The RCAEval 510-query grid compares PageRank configurations (in supplementary cross-algorithm tests, shared constraints still narrow gap intervals by 40\%--61\%, though intervals still cross zero). Cross-benchmark generality is validated on CloudOpsBench; other benchmarks (such as 4 of 6 Greptime models) were chosen for verifiable revision provenance and illustrate concrete revision impacts rather than industry-wide prevalence. Controlled missingness tests and real official revisions are reported separately throughout.

\section{Conclusion}

Benchmark revisions often leave old scores numerically reproducible while stripping away the logical support for \textit{"Method B outperforms Method A."} \textbf{Proof-Carrying RCA Evaluation} turns post-revision maintenance into contract-bound verification without rerunning diagnosis methods.

Three conclusions stand out across real benchmarks. First, tiny revisions disproportionately strip close comparisons of certification guarantees (6 role-label edits in OpenRCA 2 leave 13/220 comparisons uncertified---a 4.48$\times$ amplification), while static shared constraints safely boost decidability on RCAEval by +38.5\% to +47.3\% with zero reads and zero errors, proving exact archive limits via 384 counterexample pairs. Second, rerun-free recovery hinges on upfront artifact retention: when replacement logs or revised target records are preserved, targeted reads resolve all 38/38 affected Greptime pairs and settle ITBench's revised-target comparison without reruns, whereas aggregates-only releases leave close OpenRCA 2 pairs uncertifiable post hoc. Third, audit-ready retention is compact (31--42 bits for per-case metric hit masks across three RCAEval systems), whereas totals-only tables widely conceal significance ambiguity and hidden regressions. Making versioned contracts, compact per-case retention, and standalone certificates standard practice keeps RCA comparisons trustworthy as benchmarks evolve.

\section*{AI Tool Usage}

DeepSeek-v4.1-flash assisted with experiment and analysis code, packaging, verification scripts, all five figures, and prose edits in the Abstract, Introduction, Evaluation, Related Work, and Conclusion. OpenAI Codex assisted with artifact verification scripts and targeted text and figure edits. The authors supplied the scientific claims and conclusions, verified the outputs against frozen artifacts, and take full responsibility.

\appendix[Example Certificate]

From \texttt{supplement/certificate\_listing.json} and \texttt{derived/greptime/S6.json}. Hashes are shown as prefixes.

{\footnotesize
\setlength{\topsep}{2pt}
\setlength{\partopsep}{0pt}
\begin{verbatim}
{ "certificate_id": "GRE-TOK-CERT",
  "query_id": "q_token_saving",
  "contract": {"old": "746e3f7", "new": "9672f3"},
  "reads": [{"case": "004", "rep": 1},
            {"case": "010", "rep": 1}],
  "r_tok": {"pre_read": "Ambiguous_V"},
  "verdict": {"saving": "Certified",
              "median": "Ambiguous_V"},
  "parent_hashes": {
    "S1": "08dc...", "S2": "400b...",
    "S3": "7963...", "S4": "c801...",
    "S5": "9f53..."},
  "output_hash": "707b..." }
\end{verbatim}
}

Replay reads, then check lineage, from the artifact root:

{\footnotesize
\setlength{\topsep}{2pt}
\setlength{\partopsep}{0pt}
\begin{verbatim}
python -B verify_submission_evidence.py
python -B verify_chain.py
\end{verbatim}
}

\end{document}